\documentclass[%
 reprint,
superscriptaddress,
 amsmath,amssymb,
 aps,prx,
]{revtex4-2}

\usepackage[T1]{fontenc}
\usepackage{amsthm}
\theoremstyle{definition}

\usepackage[format=plain]{caption}
\usepackage{braket}

\usepackage{graphicx}
\graphicspath{{images/}}
\usepackage{dcolumn}
\usepackage{bm}
\usepackage{xcolor}

\usepackage{algpseudocode}
\usepackage{algorithm}

\usepackage{indentfirst}
\usepackage{hyphenat}
\usepackage{xurl}
\usepackage{hyperref}
\usepackage[normalem]{ulem}
\usepackage{ragged2e}
\usepackage{subcaption}

\usepackage{lipsum}

\expandafter\def\expandafter\normalsize\expandafter{%
    \normalsize%
    \setlength\abovedisplayskip{3pt}%
    \setlength\belowdisplayskip{4pt}%
    \setlength\abovedisplayshortskip{-1pt}%
    \setlength\belowdisplayshortskip{4pt}%
}

\begin{document}

\preprint{APS/123-QED}

\title{Heterogeneities in Cell Size Enhance the Reach of Mechanochemical Signals in Epithelial Tissues}

\author{R. F. Almada}
\email{rffalmada@ciencias.ulisboa.pt}
\affiliation{Centro de Física Teórica e Computacional, Faculdade de Ciências da Universidade de Lisboa, 1749-016 Lisboa, Portugal}
\affiliation{Departamento de Física, Faculdade de Ciências da Universidade de Lisboa, 1749-016 Lisboa, Portugal}
\author{N. A. M. Araújo}
\email{nmaraujo@ciencias.ulisboa.pt}
\affiliation{Centro de Física Teórica e Computacional, Faculdade de Ciências da Universidade de Lisboa, 1749-016 Lisboa, Portugal}
\affiliation{Departamento de Física, Faculdade de Ciências da Universidade de Lisboa, 1749-016 Lisboa, Portugal}

\author{P. Patrício}
\email{pedro.patricio@isel.pt}
\affiliation{Centro de Física Teórica e Computacional, Faculdade de Ciências da Universidade de Lisboa, 1749-016 Lisboa, Portugal}
\affiliation{Departamento de Física, Instituto Superior de Engenharia de Lisboa, Universidade Politécnica de Lisboa, 1959-007 Lisboa, Portugal}


\begin{abstract}

Epithelial tissues coordinate processes such as morphogenesis, wound healing, and cell migration through mechanochemical signals that propagate faster than diffusion alone would allow. However, the propagation of these signals takes place in tissues that are inherently heterogeneous, and the role of this heterogeneity remains poorly understood. Here, we show that cell-size variability alone, without changes in cellular connectivity, can enhance mechanochemical communication. Using a vertex model with strain-activated actomyosin assembly on irregular hexagonal networks, we find that size disorder affects recruitment differently at local and tissue scales. At the local scale, disorder broadens the distribution of activation thresholds for neighboring cells, consistently observed in one and two dimensions. At the tissue scale, however, strong disorder enhances recruitment in two dimensions by creating propagation pathways through mechanically susceptible cells. A continuum model captures this enhancement and reveals its relation to a depinning transition separating localized recruitment from sustained propagation across the tissue. Below this transition, disorder increases cluster lifetimes, hinting at the contribution of rare, highly susceptible regions, suggestive of a Griffiths-type behavior. Interestingly, disorder also slightly increases the threshold for sustained propagation. Our results identify geometric heterogeneity as a potential regulator of mechanochemical signaling, with implications for wound healing, morphogenesis, and tumors. We discuss possible experimental tests in synthetic materials, such as reactive gels.

\end{abstract}

\maketitle

{\section{Introduction}

Mechanochemical waves and pulses coordinate large-scale collective cell behavior, including morphogenesis, wound healing, tissue peristalsis and cell migration \cite{he2010tissue, antunes2013, narciso2015, notbohm2016cellular, shannon2017, hino2020erk, armon2021modeling, de2023mechanical, yu2024mechanochemical,   perez2024excitable, yamada2025mechanochemical}. These waves are essential for tissue-scale coordination because, through feedback between chemically driven deformation and strain-activated signaling, mechanochemical pulses propagate over long distances at rates far exceeding diffusive transport \cite{bailles2022mechanochemical, nalkecz2025information}.

Since cells are mechanically coupled through intercellular junctions and the extracellular matrix, local single-cell events generate long-range correlations at the tissue scale \cite{hino2020erk,alonso2017mechanochemical,  armon2021modeling}. Single-cell mechanosensitivity is well-documented, but how microscopic heterogeneity affects the emergence of tissue-scale propagation remains an open question, with previous theoretical models largely using spatially homogeneous continuum descriptions \cite{armon2021modeling,asakura2021hierarchical,staddon2022pulsatile,yin2024emergence,parmar2025spontaneous,abhishek2025excitability}. Biological tissues are inherently heterogeneous and exhibit significant cell-to-cell variability in physical and geometric properties. While continuum models provide a powerful framework for describing tissue-scale dynamics, with heterogeneity incorporated through effective fields, cell-resolution models are particularly well suited to explicitly capturing the variability in the properties and geometry of individual cells \cite{yu2024mechanochemical, perez2024excitable, koride2018epithelial, boocock2023interplay,    yu2025cell}.

In epithelial tissues, size heterogeneity is often linked to topological connectivity \cite{sanchez2016fundamental, nestor2018relating, krasnyakov2024mathematical,happel2025quantifying}. Disorder in cell connectivity can itself change mechanical stress transmission through the formation of preferred pathways, or force-chains, making it difficult to determine whether observed effects of disorder are due to local size variations or irregular connectivity \cite{nestor2018relating, krasnyakov2024mathematical,jason2016embryo, alisafaei2021long}. To disentangle the effects of geometric and topological disorder, we consider hexagonal cell sheets in which spatial heterogeneity is introduced through random vertex displacements. This allows us to systematically investigate how variations in cell size and shape affect the recruitment and propagation of mechanochemical fronts while preserving the underlying cellular connectivity.

The manuscript is organized as follows. In Sec. \ref{sec:1}, we introduce the two-dimensional vertex model and the mechanochemical feedback governing cell recruitment. We then establish the conditions for recruitment in homogeneous networks, combining vertex-model simulations with a simplified one-dimensional spring model (Sec.\ref{sec:2}). Building on this reference case, we investigate how geometric disorder affects recruitment at both local and tissue scales, revealing a substantial enhancement of signal propagation in two dimensions (Sec. \ref{sec:3}). To explore the underlying mechanisms and access larger system sizes, we introduce a continuum description in Sec. \ref{sec:4}, which reveals a depinning transition between localized and sustained propagation. We further characterize the associated scaling behavior and discuss its relation to established universality classes, including the General Epidemic Process and quenched Kardar–Parisi–Zhang dynamics. Finally, in Sec. \ref{sec:5}, we discuss the biological implications of our findings, the limitations of the models, and possible experimental tests in synthetic materials.
}

\section{Model}
\label{sec:1}

Let us consider an epithelial sheet in which actomyosin assembly and tissue deformation are dynamically coupled. An increase of actomyosin concentration increases cellular tension and changes its mechanical equilibrium \cite{alonso2017mechanochemical}. Because neighboring cells are mechanically coupled, deformation in one cell redistributes strain to its neighbors. Actomyosin assembly is assumed to be strain-activated: once the deformation of a cell exceeds a threshold, contractile assembly is triggered. Structural heterogeneity is introduced through spatial variations in cellular rest areas, which act as mechanical disorder. A localized perturbation is applied by changing the state of a central cell into a recruited state, to initiate the recruitment process, with all the other cells in a quiescent state. We define pulse \textit{propagation} as the advance of a strain-induced activation front: a cell becomes \textit{recruited} once its deformation exceeds the recruitment threshold. Additionally, we will use \textit{myosin} as a stand-in for the actomyosin complex assembly.

We consider a reduced two-dimensional vertex model. The tissue consists of $N_C$ polygonal cells connected by shared vertices and edges. The total energy is a modified version of the functional introduced by Farhadifar \textit{et al}. \cite{farhadifar2007}:

\begin{equation}
    \mathcal{E} = \sum_\alpha{\left[\frac{K}{2}\left(A_{\alpha}-A_{0,\alpha}\right)^2  + \frac{\Gamma}{2 M_\text{max}}M_\alpha P_{\alpha}^2 + \Lambda P_\alpha\right]}.
    \label{eqn:energy}
\end{equation}
Here, $\alpha$ is the index for a given cell in the network. The first term represents elastic deformation and penalizes deviations of the cell area $A_\alpha$ from the rest area $A_{0,\alpha}$, while the second represents the contractile tension modulated by myosin concentration $M_{\alpha}$ normalized relative to its saturation value $M_\text{max}$, acting on cell perimeter $P_\alpha$. $K$ is the elastic constant. $\Gamma$ sets the strength of the myosin contractility. {$\Lambda$ is the adhesion constant, which we set to zero ($\Lambda=0$) to obtain a minimal model.} Vertices on the outer boundary are fixed to eliminate global translation and dilation, and the tissue is relaxed, before the initial perturbation is applied.
 We define the area strain, 
\begin{equation}
    s_{\alpha} = \frac{A_\alpha - A_{\alpha}(0)}{A_{\alpha}(0)},
    \label{eqn:vertex1}
\end{equation}
such that $s_\alpha<0$ corresponds to compression. Note that, the strain is relative to the initial area and not relative to the prescribed rest area $A_{0,\alpha}$, ensuring that heterogeneous tissues start from a zero-strain state. 

The system evolves through an energy minimization scheme that drives the displacement of vertices in an overdamped regime:
\begin{equation}
    \mu \frac{d\mathbf{r}_i}{dt} = -\frac{\partial \mathcal{E}}{\partial {\mathbf{r}_i}}, 
    \label{eqn:vertex2}
\end{equation}
where $\mathbf{r}_i$ is the position of vertex $i$, $\mu$ is the effective friction coefficient, from interactions between neighboring cells and between cells and a substrate. 

Myosin assembly is assumed to be stretch-activated. The evolution of myosin concentration on cell $\alpha$, $M_{\alpha}$ is given by:

\begin{equation}
    \begin{split}
        \frac{dM_{{\alpha}}}{dt} &=  g_{+}(s_\alpha)\left[M_\text{max}-M_\alpha\right] - g_{-}(s_\alpha)\left[M_{{\alpha}}-M_0\right],\\
        g_{+}(s_\alpha) &= k_{+} H(s_\alpha-s_\text{thr}),\\
        g_{-}(s_\alpha) &= k_{-}\left[1- H(s_\alpha-s_\text{thr})\right],
    \end{split}
    \label{eqn:vertex3}
\end{equation}
where $g_{+}$ and $g_{-}$ are assembly and disassembly rates which are strain dependent, with associated constants $k_+$ and $k_-$, respectively. $H$ is the Heaviside step function and $s_\text{thr}$ is the activation threshold.  {$M_0$ is the baseline concentration, which determines the sensitivity of the tissue to perturbations that may trigger recruitment. It shifts the reference state and can be absorbed into a redefinition of equilibrium variables in the bulk relaxation regime (Suppl. Mat. A).} $M$ is bounded between $M_0$ and $M_\text{max}$. At the stationary state when no recruitment is active, $M = M_0$. We consider $M_0 = 0$, as the contraction dynamics is primarily driven by the variation from this baseline. The assembly dynamics is modeled by reaction kinetics, inspired by previous numerical results on contractile pulses and stretch-activated purse-string assembly in the vertex model \cite{zulueta2018, perez2024excitable}.
This formulation contains a single feedback loop: strain activates contractility and contractility redistributes strain through mechanical coupling. For a minimal descriptive model, we set $k_{+}= k_{-} = k$. After nondimensionalization and absorbing constant offsets into the reference state, the coupled system reduces to:
\begin{equation}
    \begin{split}
        \tilde{\mathcal{E}} &=  \frac{1}{2}\sum_{\alpha} \left[(a_\alpha - {a_{0,\alpha}})^2 +\gamma_0 m_\alpha p^2_\alpha\right],\\
        \tau_r \frac{\partial \tilde{\mathbf{r}}_i}{\partial t} &=-\frac{\partial \tilde{\mathcal{E}}}{\partial \tilde{\mathbf{r}}_i}, \qquad \text{and}\\
        \tau_m \frac{\partial m_\alpha}{\partial t} &= H(s_\alpha - s_\text{thr}) -m_\alpha.
        \label{eqn:reducedenergy}
    \end{split}
\end{equation}
$a_\alpha = A_\alpha/A_0$, $a_{0,\alpha} = A_{0,\alpha}/A_0$ and $p_\alpha = P_\alpha/\sqrt{A_0}$ are the nondimensional cell areas, rest areas and perimeters, respectively. $m_\alpha = (M_\alpha -M_0)/(M_\text{max}-M_0)$ is the relative normalized myosin filament concentration, between 0 and 1, and $\gamma_0 = \Gamma (M_\text{max}-M_0)/K A_0 M_\text{max}$ is the rescaled contractility parameter. $A_0 =  \braket{A_{0,\alpha}}$ is the average rest area. $\tau_r = \mu/(K A_0)$ sets the mechanical characteristic timescale and $\tau_m = 1/k$ is the characteristic timescale of myosin response. The positions are normalized by $\sqrt{A_0}$.

Disorder enters solely through spatial heterogeneity in $A_{0,\alpha}$. {Vertex model with heterogeneous rest areas have also been investigated in previous studies, primarily in the context of mechanical equilibrium and tissue rigidity} \cite{arzash2025rigidity, godolphim2025parameter}. The equations above define a minimal mechanical-chemical coupled system controlled by three factors: the coupling strength $\gamma_0$, the chemical timescale $\tau_m$, and the spatial distribution of rest areas. In the absence of disorder ($A_{0,\alpha}=A_0$), the system admits a well-defined recruitment threshold in the $(\gamma_0,\tau_m)$ parameter space separating quiescent relaxation from propagating recruitment. This homogeneous limit serves as the reference state for assessing how geometric heterogeneity modifies both the recruitment threshold and the structure of recruitment fronts.

\section{Homogeneous Model and Recruitment Threshold}
\label{sec:2}

\subsection{2D Vertex Model} 

We first analyze the homogeneous model. All cells have the same rest area, $A_{0,\alpha} = A_0$, and no $T_1$ rearrangements are allowed. The topology remains fixed, allowing us to isolate the elastic response of the network  from plastic rearrangements. The system has $N_C = 441$ cells. We consider 18 equally spaced values of the coupling strength $\gamma_0 \in [0.05, 0.23]$ and 15 values of the timescale ratio, $\tau_m/\tau_r \in [1/5, 5]$ equally spaced in a logarithmic scale.
Simulations are run up to $T_\text{sim} = 15 \tau_r$, which is sufficient for mechanical relaxation in the absence of recruitment over the parameter range considered. The strain threshold is fixed at  $s_\text{thr} = 0.05$. {The diameter of a circle with area $A_0$,  $l_c = 2 \sqrt{A_0/\pi}$, (or $2/\sqrt{\pi}$ in normalized units) serves as the characteristic cell length}. Initially, all cells have zero myosin concentration except for the central cell, where recruitment is initiated. The boundary vertices are fixed, therefore conserving the total tissue area.

\begin{figure}
    \centering
    \includegraphics[width=0.47\textwidth]{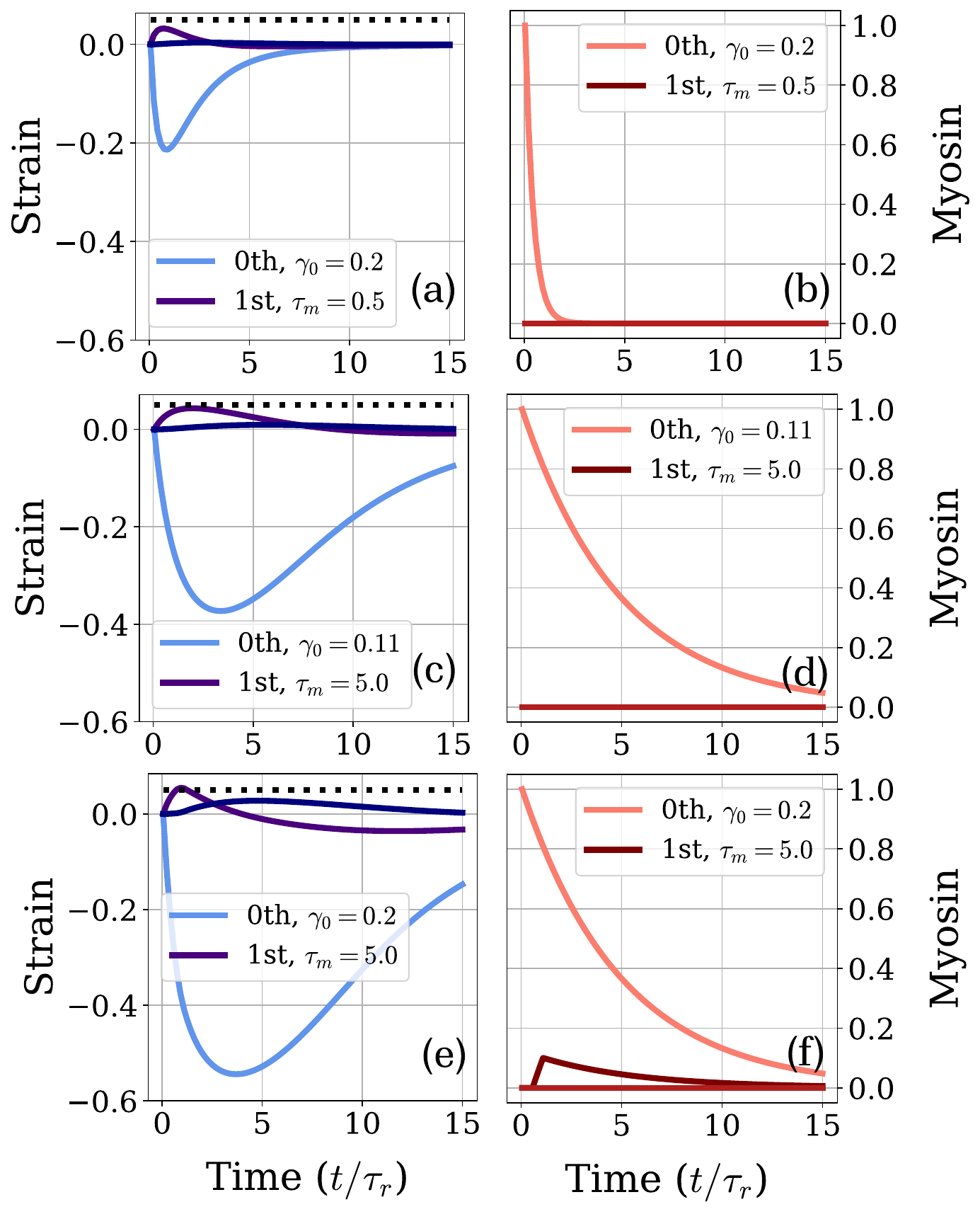}

    \caption{\small a-b) - Strain (left) and myosin concentration (right) as a function of time in normalized units, for $\gamma_0 = 0.2, \tau_m = 0.5$. c-d) - Strain (left) and myosin concentration (right) as a function of time in normalized units, for $\gamma_0 = 0.11, \tau_m = 5$.  e-f) - Strain (left) and myosin concentration (right) as a function of time in normalized units, for $\gamma_0 = 0.2, \tau_m = 5$. The legends indicate the $0$th cell (the source) as well as the first and second neighboring  cells. The black dashed line in the strain plots correspond to recruitment threshold $s_\text{thr}$.}
    \label{fig:1}
\end{figure}

As we vary both $\gamma_0$ and $\tau_m$, we observe two distinct behaviors. 
For small $\tau_m$ (Fig \ref{fig:1}a-\ref{fig:1}b) or $\gamma_0$ (Fig. \ref{fig:1}c-\ref{fig:1}d), the initial perturbation remains localized, either because myosin decays before generating significant deformation or the resulting contraction is too weak to trigger recruitment in the neighboring cells. However, for sufficiently large values of both $\gamma_0$ and $\tau_m$, recruitment can be induced on neighboring cells (Fig. \ref{fig:1}e-\ref{fig:1}f).

\subsection{1D 3-Spring Model}

To illustrate the minimal conditions for mechanically induced recruitment, we consider a one-dimensional three-spring model with fixed boundaries. The central element (length $r_m$) is coupled to two symmetric neighbors (length $r_s$). The energy then is given by:

\begin{equation}
    \begin{split}
        \mathcal{E} = \frac{K}{2}\sum_\alpha{\left[(r_\alpha-r_0)^2 + \gamma_0 m_\alpha r_\alpha^2 \right]} \\= K \left[\frac{1}{2}(r_m-r_0)^2 + (r_s-r_0)^2 \right.\\
        \left.+ \gamma_0 \left( \frac{1}{2} r_m ^2 m_m  + r_s^2 m_s\right)\right].
    \end{split}
\end{equation}
Fixed boundary constraints impose constant total length of the spring chain, and therefore:
\begin{equation}
    r_s = \frac{3r_0-r_m}{2}.
    \label{eqn:constraint1}
\end{equation}
Mechanical relaxation obeys:
\begin{equation}
    \begin{split}
        \tau_r \frac{d r_m}{dt} =  \frac{3}{2} (r_0-r_m) \\+ \gamma_0  \left[ \frac{1}{2}\left(3r_0-r_m\right)m_s -  r_m m_m\right],
    \end{split}
    \label{eqn:effective1}
\end{equation}
with relaxation timescale $\tau_r = \mu/K$. Myosin dynamics follow:
\begin{equation}
    \tau_m \frac{d m_i}{dt} = H(r_i-r_\text{thr})-m_i,
    \label{eqn:myosin2}
\end{equation}
where $r_\text{thr} = (1+s_\text{thr})r_0$ is the threshold length for myosin production. In the regime ($\tau_r \ll \tau_m$), the dynamics of spring length $r_m$ and myosin assembly $m_m$ effectively decouple. The spring rapidly relaxes to:
\begin{equation}
    r_m^\text{min}(t) = \frac{3}{3+2\gamma_0 m_m(t)}r_0.
    \label{eqn:effective2}
\end{equation}
When $\tau_m \ll \tau_r$, myosin relaxes before substantial deformation can accumulate, preventing recruitment.

Recruitment of neighboring cells requires $r_s \geq r_\text{thr}$, which implies:
\begin{equation}
    r_m \leq 3 r_0 - 2 r_\text{thr}.
    \label{eqn:effective4}
\end{equation}
Using $r_m^\text{min}$, we obtain the asymptotic coupling threshold:
\begin{equation}
    \gamma_0^\infty = 3 \frac{r_\text{thr}-r_0}{3 r_0 - 2 r_\text{thr}}.
    \label{eqn:effective5}
\end{equation}
This threshold marks the minimal mechanical coupling required for recruitment in the slow-chemical limit. 

\begin{figure}[]

    \centering
    \includegraphics[width=0.47\textwidth]{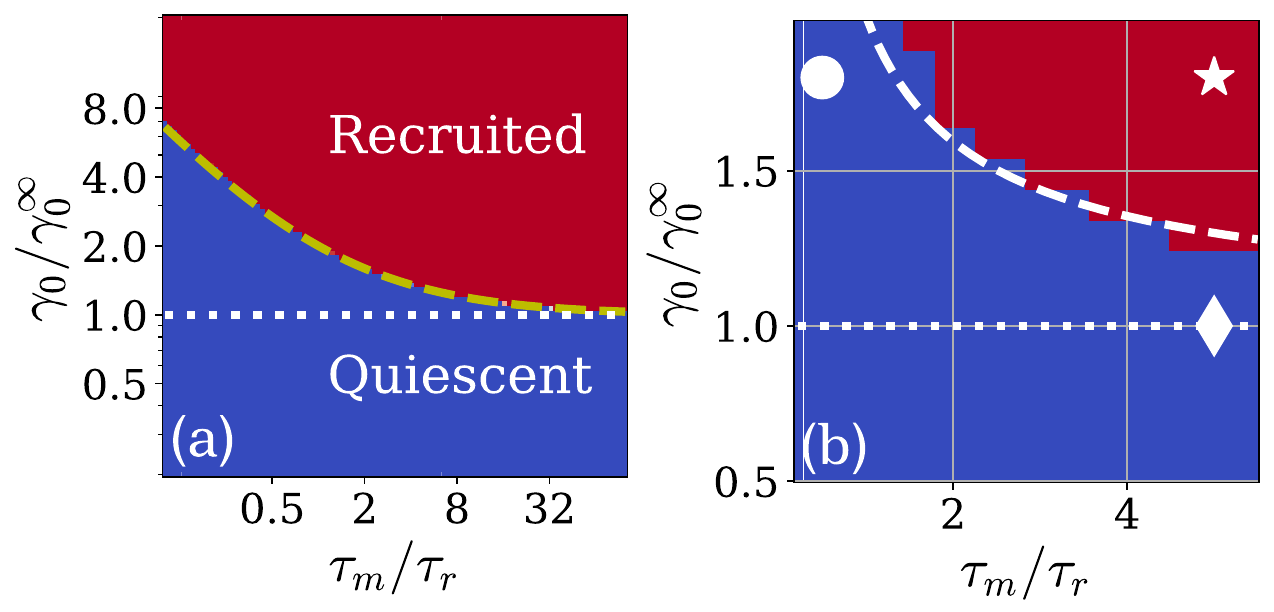}
    \caption{\small a) Behavior diagram in the $(\gamma_0,\tau_m)$ parameter space for the 1D effective model in log-log scale. The yellow dashed line corresponds to the threshold fit with $\gamma_0$ in function of $\tau_m^{-3/4}$. b) Behavior diagram in the $(\gamma_0,\tau_m)$ parameter space for the 2D vertex model. The white dashed line corresponds to the threshold fit with $\gamma_0$ in function of $\tau_m^{-3/4}$ from the 1D model. The example runs showed in Fig \ref{fig:1} are respectively the circle (\ref{fig:1}a-b), the diamond (\ref{fig:1}c-d) and the star (\ref{fig:1}e-f).}
    \label{fig:2}
\end{figure}

The behavior diagram provides a global view of the recruitment conditions, delineating the regimes where myosin assembly propagates to other cells (Recruited regime, in red) versus where it remains localized in the same cell (quiescent regime, in blue) (Fig. \ref{fig:2}). 

Finite chemical timescales shift the threshold away from $\gamma_0^\infty$. Numerically, the boundary is well approximated by the empirical scaling:

\begin{equation}
    \gamma_0^\text{thr}\approx \gamma_0^\infty\left[1+\left(\frac{\tau_m}{\tau_r}\right)^{-0.74(9)}\right],
    \label{eqn:effective6}
\end{equation}
where the exponent is obtained by fitting the values $\gamma_0^\text{thr}/\gamma_0^\infty-1$ to the values of $\tau_m/\tau_r$ at the boundary, indicating that faster chemical dynamics increase the required coupling strength.

\subsection{Recruitment threshold to first-neighbor cells}
We now consider a two-dimensional mean-field model with a central recruited cell and $N_p$ first neighbors in a quiescent state. Assuming that the total area is conserved, $N_p a_p + a_\alpha = N_p + 1$, contraction of the recruited cell must be balanced by stretching of the surrounding cells. We use the geometric relation $a_\alpha = \rho p_\alpha^2$, where $\rho$ is the isoperimetric ratio, which we assume to be fixed \cite{almada2025healing}. For a single recruited cell, the energy can be written as:

\begin{equation}
    E_\alpha=  \frac{K A_0^2}{2}\left[(a_\alpha-1)^2 + \frac{\gamma_0}{\rho}  a_\alpha + \frac{1}{N_p}{(1-a_\alpha)^2} \right],
\end{equation}
where $a(0) = 1$ for all cells. Minimization of $E_\alpha$ gives the equilibrium area:

\begin{equation}
    a_\text{eq} = \left(1-\frac{N_p}{2(N_p+1)}\gamma_0 p_\text{crit}^2\right),
\end{equation}
where $p_\text{crit} = \rho^{-1/2}$. The corresponding equilibrium strain is therefore:
\begin{equation}
    s_\text{eq} = a_\text{eq}-1 = -\frac{N_p}{2(N_p+1)}\gamma_0 p_\text{crit}^2.
\end{equation}
Assuming that the resulting change in area is redistributed equally among the $N_p$ neighbors, each neighbor experiences a strain of magnitude $|s_\text{eq}|/N_p$. Recruitment requires this strain to exceed the threshold $s_\text{thr}$, leading to the mean-field recruitment condition:

\begin{equation}
    \gamma_{0,\mathrm{MF}}^\infty = \frac{2 (N_p+1)}{p_\text{crit}^2}s_\text{thr}.
    \label{eqn:threshold2D}
\end{equation}
This expression illustrates how the recruitment threshold depends on the network coordination number and provides a simplified reference for the 2D system. It does not account for the full geometrical and mechanical couplings present in the vertex model, whose recruitment threshold is determined numerically. For the numerical simulations, we use a strain threshold of $s_\text{thr}=0.05$. Using Eq. (\ref{eqn:effective6}), we estimate the asymptotic recruitment threshold to be $\gamma_0^{\infty}\approx 0.11(2)$, consistent with the numerically determined threshold $\gamma_0^\text{thr}=0.14(2)$ for $\tau_m=5\tau_r$. The numerical threshold is higher than the mean-field prediction of $\gamma_0^\infty \approx 0.05$, as expected from the additional geometrical and mechanical constraints of the full vertex model. More importantly, Eq. (\ref{eqn:threshold2D}) provides an analytical relation that captures how the recruitment threshold scales with the number of neighboring cells $N_p$, the critical perimeter $p_{\mathrm{crit}}$, and the strain threshold $s_{\mathrm{thr}}$, offering insight into the parameters controlling mechanochemical recruitment.

\section{Disorder}
\label{sec:3}

Disorder breaks translational symmetry, with spatially dependent mechanical susceptibility. We now study how that alters the recruitment threshold and the spread of the myosin recruitment front.
We start from a hexagonal tiling with uniform rest area $A_{0,\alpha} = A_0$, and displace each vertex position $\mathbf{r}_i$ as:
\begin{equation}
    \mathbf{r'}_i = \mathbf{r}_i + \xi_i\text{,   }\text{   } \text{   }\text{   }\xi_i^\mu \sim U(-\Xi,\Xi),
\end{equation}
where each component of $\xi_i$ is drawn independently from a uniform distribution with amplitude $\Xi$. The dimensionless parameter $\Delta_{A} = \Xi^2 \pi/A_0$ controls the strength of disorder. Because  disorder is introduced through independent vertex displacements, rest-area correlations decay rapidly beyond nearest neighbors through shared vertices (Suppl. Mat. B).

\subsection{Simulations}

We consider systems with $N_C \in \{121, 225, 441\}$ and fix $\tau_m = 5 \tau_r$, separating the mechanical and chemical timescales over the simulation window $T_\text{sim} = 15 \tau_r$. In the homogeneous system, the recruitment threshold is $\gamma_0^\text{thr} \approx 0.14$. We consider five disorder strengths, $\Delta_{A} \in \{0.05, 0.15,0.3,0.6, 0.9\}$, and coupling strengths spanning $\gamma_0 \in [0.01, 0.37]$, with the strain threshold fixed at $s_\mathrm{thr}=0.05$. For each pair $(\gamma_0,\Delta_{A})$, we simulate twenty independent disorder realizations for each system size. The same disorder realizations are used across the coupling strengths at a given disorder amplitude. Reported means and standard deviations are calculated across the disorder ensembles. For clarity, figures primarily display results for the weakest and strongest strengths of disorder. The shaded regions correspond to confidence intervals determined by $\sigma_\text{runs}/\sqrt{N_\text{runs}}$ where $\sigma_\text{run}$ is the standard deviation across runs and $N_\text{runs}$ is the number of runs.

To compare the results of the two-dimensional disordered vertex with a simpler one-dimensional system, we perform analogous simulations using a disordered 1D spring model. The system consists of $N = 21$ springs with the fixed endpoints. Geometric disorder is introduced by independently displacing each vertex according to:
\begin{equation}
    x_i'= x_i + \xi_i^x, \xi_i^x \sim U(-\Xi,\Xi),
\end{equation}
where $\xi^x_i$ denotes a random variable drawn from a uniform distribution with amplitude $\Xi$. The disorder parameter is expressed in dimensionless form as $\Delta_r = \Xi/r_0$ where $r_0$ is the initial rest length before displacement. As in the two-dimensional model, the resulting rest-length disorder is spatially correlated only between nearest neighbors. 

We consider the same timescales for the 1D system, ten disorder amplitudes spanning $\Delta_r \in [0.01,0.5]$, and thirty coupling strengths spanning $\gamma_0 \in [0.1\gamma_0^\text{thr},10\gamma_0^\text{thr}]$ equally spaced in a logarithmic scale. For each pair of parameters, we simulate forty independent disorder realizations.

\subsection{Recruitment probability of the first neighbor}

\begin{figure}

    \centering
    \includegraphics[width=0.47\textwidth]{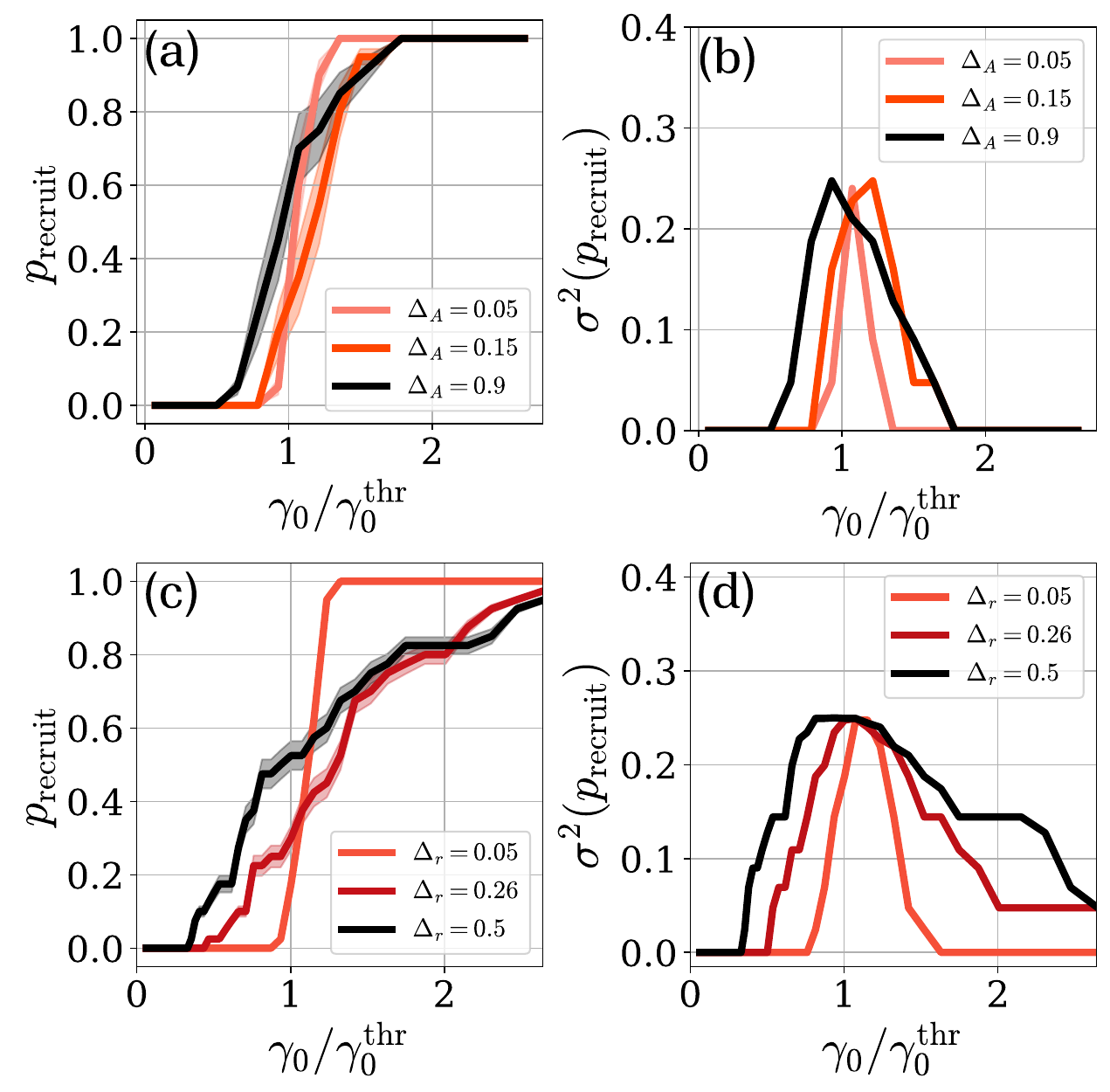}

    \caption{\small a) $p_\text{recruit}$ as a function of $\gamma_0/\gamma_\text{thr}$ for different $\Delta_A$ values for the 2D Vertex model. b) Variance $p_\text{recruit}$ as a function of $\gamma_0/\gamma_\text{thr}$ for different $\Delta_A$ values for the 2D Vertex model. c) $p_\text{recruit}$ as a function of $\gamma_0/\gamma_\text{thr}$ for different $\Delta_r$ values for the 1D effective model. d) Variance of $p_\text{recruit}$ as a function of $\gamma_0/\gamma_\text{thr}$ for different $\Delta_r$ values for the 1D effective model.  Ensemble averages and variances across 20 realizations for the 2D model and 40 realizations for the 1D model.}
    \label{fig:3}
\end{figure}

For each disorder realization, we compute the first neighbour recruitment probability ($p_\text{recruit}$), defined as a fraction of realizations with full recruitment of the first layer. The variance is equivalent to $p_\text{recruit}(1-p_\text{recruit})$, and numerically obtained as the variance of realizations with full recruitment.  

As shown in Fig.~\ref{fig:3}a, $p_\text{recruit}$ increases monotonically with coupling strength. Introducing structural disorder slightly decreases the activation slope; however, at the nominal threshold, $p_\text{recruit}$ consistently approaches $50\%$ across all disorder amplitudes. 

A corresponding trend emerges in the variance (Fig.~\ref{fig:3}b), where peak variability is centered at the homogeneous recruitment threshold. Under strong disorder, this variance peak becomes increasingly asymmetric, exhibiting higher variability at coupling strengths above the threshold. This behavior is qualitatively captured by the 1D disordered spring model (Figs.~\ref{fig:3}c and \ref{fig:3}d), suggesting that initial recruitment features are consistent with initiation statistics of a random threshold model.

\subsection{Global recruitment}

\begin{figure}
    \centering
    \includegraphics[width=0.47\textwidth]{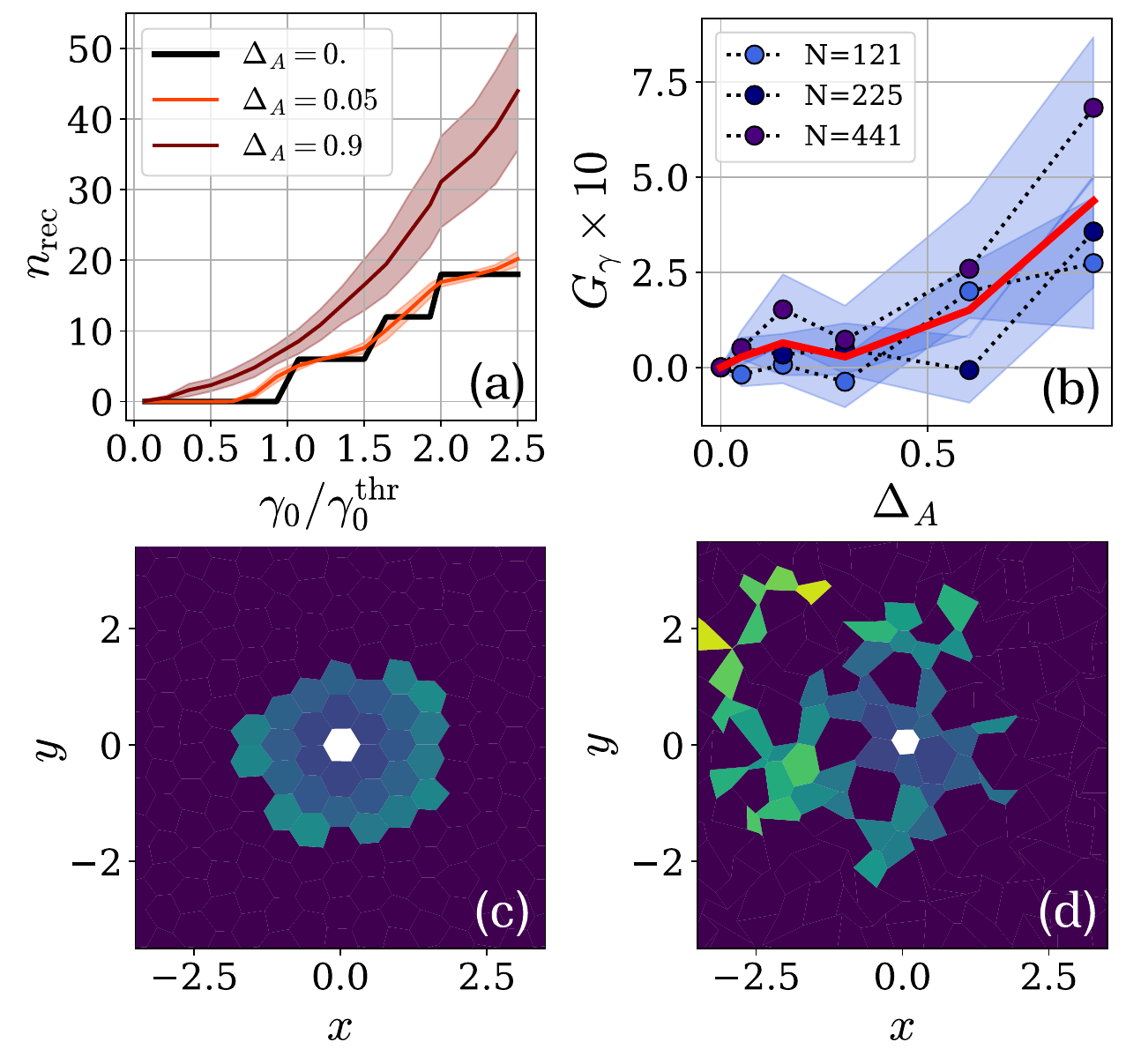}

    \caption{\small a) Number of recruited cells as a function of $\gamma_0/\gamma_0^\text{thr}$ for fixed $\Delta_{A}$ in the 2D Vertex model ($N=441$ cells).  b) Relative gain as a function of $\Delta_A$ across multiple system sizes. (c) One realization for ($N=441$ cells) at $\Delta_A = 0.05$ and $\gamma_0 = 0.37$. The colormap shows the recruitment time for each site. (d) One realization for ($N=441$ cells) at $\Delta_A = 0.9$ and $\gamma_0 = 0.37$. The colormap shows the recruitment time for each site. Ensemble averages across 20 realizations. The shaded areas correspond to confidence intervals}
    \label{fig:4}
\end{figure}

 The number of recruited cells, $n_\text{rec}(t)$, is the total number of cells that had a nonzero value of $m_\alpha$ at any time, up to time $t$.

{ Figure \ref{fig:4} shows the number of recruited cells as a function of coupling $\gamma_0$ across different values of $\Delta_A$. While increasing $\gamma_0$ drives recruitment, the underlying propagation mechanics differ. For the homogeneous system, recruitment occurs layer by layer. Subsequent layers are only activated once specific thresholds are met, consistent with sequential activation. weak levels of tissue disorder (e.g., $\Delta_A = 0.05$) smooth this step-like propagation into a continuous front without drastically altering total recruitment volume. Strikingly, a strong level of disorder (e.g., $\Delta_A = 0.9$) not only smooths the recruitment curve but markedly increases the total number of activated cells relative to the homogeneous baseline (Fig.~\ref{fig:4}a). This indicates a disorder-induced enhancement of the recruitment process.

The relative gain is defined as the relative variation in recruitment across the span of the $\gamma$ interval considered:
\begin{equation}
    G_\gamma = \frac{\sum_{\gamma_\text{min}}^{\gamma_\text{max}}{\langle n_\text{rec}(\Delta_A)\rangle}-n_\text{rec}(0)}{\sum_{\gamma_\text{min}}^{\gamma_\text{max}}{n_\text{rec}(0)}},
    \label{eq:gain}
\end{equation}
where $\gamma_\text{min}$ and $\gamma_\text{max}$ are respectively the minimum and maximum values of $\gamma_0$ considered for the numerical simulations. The enhancement is captured by this metric and shows a nonlinear dependence in the $\Delta_A$ parameter (Fig.~\ref{fig:4}b). This behavior is distinct from that observed in random threshold models. This discrepancy implies that the mechanism driving enhanced propagation appears to rely on additional factors beyond simple random threshold models. We show two particular realizations in (Fig.~\ref{fig:4}c - ~\ref{fig:4}d) with weak disorder $\Delta_A = 0.05$ having $29$ recruited cells and strong disorder $\Delta_A = 0.9$ having $47$ recruited cells. The latter is branchlike with some overhangs, whilst weak disorder only shows minor increase in recruitment levels (Suppl. Mat. G, Fig. 5).

\subsection{Radial distribution}

To understand whether the recruited cluster grows compactly or develops a branchlike structure, we examine the strain and myosin's radial distributions at the final time step. We focus on the strongest coupling considered in our simulations $\gamma_0 = 0.37$.  

\begin{figure}
    
    \centering
    \includegraphics[width=0.47\textwidth]{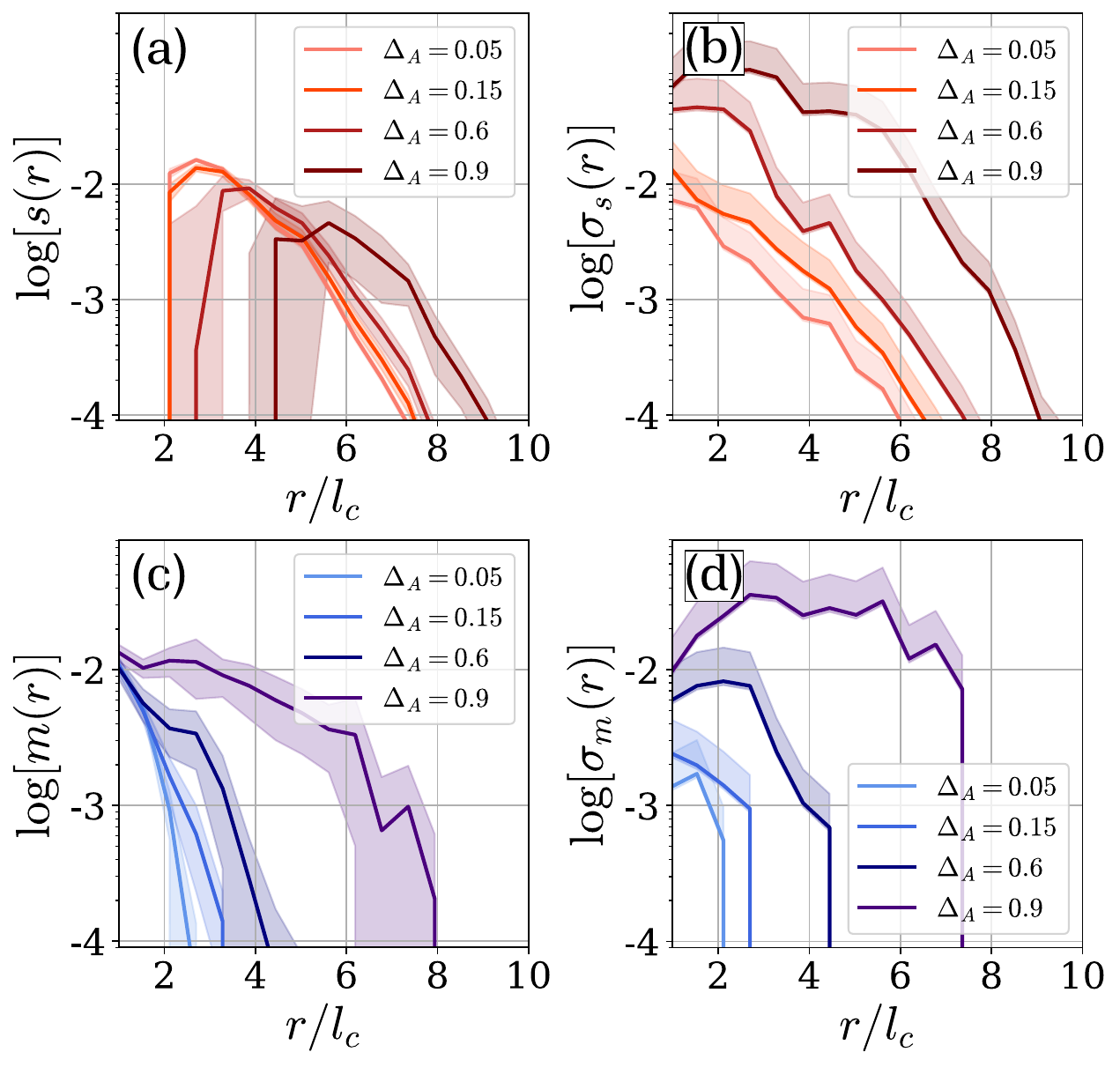}

    \caption{\small a) Radial strain as a function of distance for fixed $\Delta_{A}$.  b) Radial strain deviation as a function of distance for fixed $\Delta_{A}$. (c) Radial myosin as a function of distance for fixed $\Delta_{A}$. (d) Radial myosin deviation as a function of distance for fixed $\Delta_{A}$. Ensemble averages and deviations across 20 realizations. The shaded areas correspond to confidence intervals}
    \label{fig:5}
\end{figure}

Figure \ref{fig:5}a shows that the radial strain starts negative near the source, indicating a region of compressive strain, followed by a region of positive, extensive strain that spreads through the remainder of the tissue. The shape is similar across different disorder levels, but the peak positive strain moves forward slightly. Additionally, the radial strain at stronger disorder levels ($\Delta_{A} = 0.9$) is two orders of magnitude larger than strain for weak disorder levels ($\Delta_{A} = 0.05$) at a similar radial distance. Since all other parameter values are held fixed, the observed enhancement is associated with the increase in disorder amplitude. To quantify how this strain field propagates into the tissue, we fit a Gaussian profile to the positive strain tail and extract the characteristic decay length $r_c$ (Table \ref{tab:gaussian_fits}).

\begin{table}[h!]
\caption{Fits for the scaling relation  $s \propto s_0 \exp(-r^2/r_c^2)$, for weak and strong disorder values.}
    \centering
    \begin{tabular}{|c|c|c|c|}\hline
       Disorder ($\Delta_A$) &  $s_0$ & $r_c$ & R-value  \\\hline
 $0.05$ & $0.075$ & $2.82$ & $0.990$\\\hline
         $0.9$ & $0.189$&  $3.25$ & $0.993$ \\ \hline
    \end{tabular}
    \label{tab:gaussian_fits}
\end{table}

 The same trend is observed in the radial deviation (Fig. \ref{fig:5}b), which serves as a proxy for the angular strain distribution. Higher variability is consistent with more localized strain centers within each layer. And this variability in the strain field corresponds to a similar observed variability in myosin recruitment.
 
The myosin radial distribution reveals a similar enhancement: both the mean concentration and its angular variability increase significantly with disorder. At weak disorder, the myosin concentration decays rapidly to zero. At strong disorder,  it extends much further into the tissue. The deviation peaks at the edge of the recruited cluster under strong disorder, rather than decaying monotonically as in the weak disorder, consistent with a propagation front driven by rare susceptible regions (Figs. \ref{fig:5}c and \ref{fig:5}d).  The characteristic decay length increases more than threefold  from $r_c = 1.32$ at weak disorder to $r_c = 4.15$ at strong disorder (Table \ref{tab:gaussian_fits2}).

\begin{table}[h!]
    \caption{Fits for the scaling relation  $m \propto m_0 \exp(-r^2/r_c^2)$, for weak and strong disorder values.}
    \centering
    \begin{tabular}{|c|c|c|c|}\hline
       Disorder ($\Delta_A$) &  $m_0$ & $r_c$ & R-value  \\\hline
 $0.05$ & $0.022$ & $1.32$ & $0.996$\\\hline
         $0.9$ & $0.017$&  $4.15$ & $0.962$ \\ \hline
    \end{tabular}
    \label{tab:gaussian_fits2}
\end{table}

}

\section{Continuum model}
\label{sec:4}

We now derive a continuum model to access long time and length scales. The derivation assumes weak disorder, such that fluctuations are smaller than the characteristic cell size, fast shape relaxation alongside an isoperimetric relation.  We reuse the symbol $\Delta_A$ for the continuum disorder strength for easy comparison, but the two are not equivalent: in the vertex model it sets the variance of vertex displacements, whereas here it sets the variance of the rest-area field. We also assume long-wavelength deformations relative to the characteristic cell size. Under these assumptions, variations in cell shape are higher order corrections, yielding the leading-order continuum description (Suppl. Mat. C).

Writing the nondimensional area $a = a_0(1+s)$, where $s = s_\text{thr} \bar{s}$ is the area strain, the nondimensional continuum dynamics become:
\begin{equation}
    \begin{split}
        a_0 \frac{\partial \bar{s}}{\partial \bar{t}} = \bar{\nabla}^2(a_0 \bar{s} +\gamma m),\\
        \tau \frac{\partial m}{\partial \bar{t}} = H(\bar{s}-1)-m,
        \label{eq:continuum}
    \end{split}
\end{equation}
where $\bar{s}(\mathbf{\bar{r}},t)$ is the normalized area strain, $a_0(\mathbf{\bar{r}})$ is the spatially varying rest-area field, and $m(\mathbf{\bar{r}},t)$ is the normalized myosin concentration. We normalize length by $\sqrt{A_0}$ and time by $A_0/D_r$ and introduce the reduced variables $\gamma = \gamma_0 p^2_\text{crit}/ 2 s_\text{thr}$ and $\tau = \tau_m D_r/A_0$ to simplify tracking of variables. $\bar{\nabla}$ represents a gradient with respect to the normalized length. $D_r = K A_0^{2}/2\mu$ is the mechanical diffusivity that sets the rate at which strain relaxes and redistributes through the tissue. 

The continuum model preserves the same mechanochemical feedback as the discrete model: strain promotes myosin recruitment, while myosin generated contractility redistributes strain through mechanical relaxation.

\subsection{Homogeneous limit}

\begin{figure}
    
    \centering
    \includegraphics[width=0.47\textwidth]{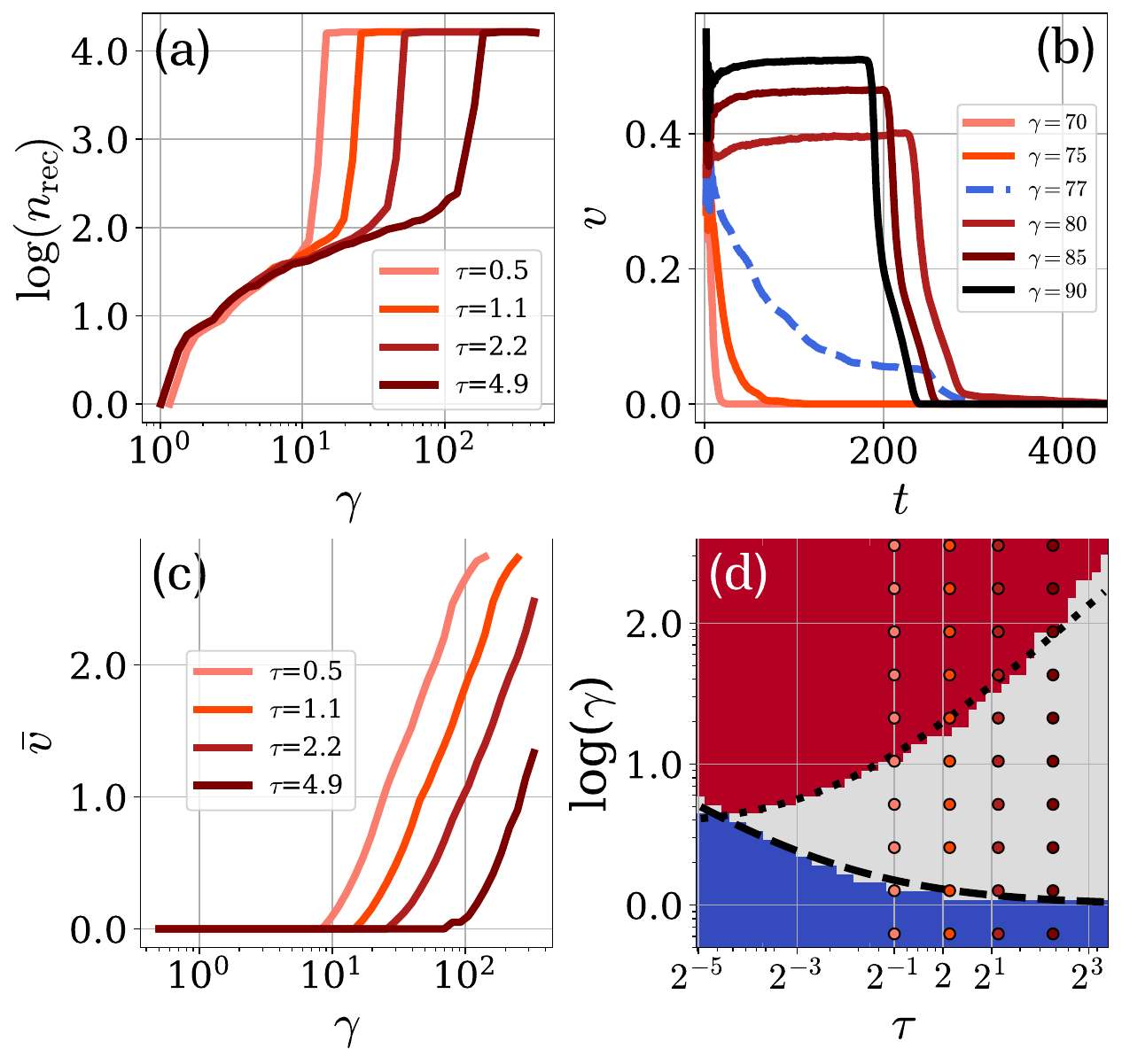}
    
    \caption{\small a) Number of recruited sites as a function of $\gamma$ for different values of $\tau$ (log-log scale).  b) Velocity as a function of time for different $\gamma$ and a fixed $\tau = 2$. (c) Velocity as a function of $\gamma$ for different values of $\tau$ (log-linear).  (d) Behavior diagram in the $(\gamma,\tau)$ parameter space for the 2D continuum model. The dashed lines corresponds to fits for the recruitment and depinning thresholds with $\gamma$ in function of $\tau$ and the dotted lines correspond to the curves displayed in figures 6a and 6c. Values for the homogeneous model ($128\times128$ square lattice).}
    \label{fig:6}
\end{figure}

We first investigate the homogeneous continuum model to establish its recruitment dynamics and assess finite-size effects. We numerically integrate the model for system sizes \(L\in\{64,128,256\}\), corresponding to \(N=L^2\) degrees of freedom, and simulation times \(T_\text{sim}=500 A_0/D_r\). The coupling strength and chemical timescale are varied over \(\gamma\in[0.5,500]\) and \(\tau\in[0.05,10]\), respectively, using logarithmically spaced parameter values. We find that the observed dynamics remain qualitatively consistent across the system sizes considered, and therefore use \(L=128\) for the subsequent dynamical analysis.

In the homogeneous limit, $a_0(\mathbf{r})=1$, the continuum model reproduces the recruitment threshold observed in the discrete models, separating quiescent and recruiting behavior. Within the recruiting regime, we identify a second transition between pinned and sustained propagation. At intermediate coupling strengths, the recruited cluster reaches a finite, system-size-independent extent, while above a critical coupling $\gamma_\text{crit}$ it grows to the system boundary for all system sizes considered (Fig. \ref{fig:6}a for a $128\times128$ grid). The maximum recruitment size in the pinned regime depends only weakly on $\tau$.

Because recruitment occurs at the boundary of the recruited domain, we characterize propagation through the front velocity $v = d R_g/dt$, where $R_g$ is the radius of gyration of the recruited cluster. At fixed $\tau$, the time dependence of $v$ differs qualitatively across regimes. Below $\gamma_\text{crit}$, $v$ decays to zero after an initial burst. Above $\gamma_\text{crit}$, $v$ settles to a constant value until the front reaches the boundary, after which it drops rapidly to zero. Close to $\gamma_\text{crit}$, the decay is much slower and approximately power, so that in finite systems, the front may reach the boundary before $v$ vanishes (Fig. \ref{fig:6}b).

We therefore define $\bar{v}$ as its average over this plateau, and study it as a function of $\gamma$. To exclude the initial transient, we begin the averaging after a finite time window determined by the largest $\tau$ considered ($\tau = 10$). The end of the sustained-growth regime is identified from the decline of $dn_\text{rec}/dt$. Below $\gamma_\text{crit}$, $\bar{v}=0$, as the tissue never enters sustained growth. Above $\gamma_\text{crit}$, $\bar{v}$ increases with $\gamma$, a hallmark of a depinning transition. Changing $\tau$ shifts the depinning curve without altering its shape (Fig. \ref{fig:6}c), and the boundary is well described by a linear fit,
\begin{equation}
    \gamma_\text{crit} = 12.5(5) \tau + 2.6(7).
    \label{eq:depinningbound}
\end{equation}
In the sustained regime, the velocity is well described by $\bar{v} = \sqrt{\gamma/\tau}$ ($R^2 =0.996$) consistent with the linear wave speed of the disorder-free interface equation, Eq. (\ref{eq:propagationboundary}), presented below.  Combining Eq. (\ref{eq:depinningbound}) with the recruitment threshold of Eq. (\ref{eqn:effective6}), we obtain a refined behavior diagram with three regimes: quiescent ($\gamma < \gamma_\text{thr}(\tau)$, blue region), pinned ($\gamma_\text{thr}(\tau) < \gamma < \gamma_\text{crit}(\tau)$, gray region) and sustained ($\gamma>\gamma_\text{crit}(\tau)$, red region) (Fig \ref{fig:6}d).

\subsection{Heterogeneous limit}

We first investigate how geometric disorder affects recruitment in the subcritical regime and compare the results with those obtained from the heterogeneous vertex model. We numerically integrate the continuum model for system sizes $L\in\{11,21,41\}$, considering coupling strengths $\gamma\in[0,10]$ and disorder amplitudes $\Delta_A\in[0,0.95]$. For each parameter combination, we perform 50 independent disorder realizations and quantify the enhancement of recruitment using the gain defined in Eq. $\eqref{eq:gain}$. We examine its dependence on disorder strength and system size to assess whether the enhancement observed in the vertex model is reproduced by the continuum description. The derivation assumes weak disorder; we nevertheless explore up to $\Delta_A = 0.95$, where $a_0$ remains positive, and find the same qualitative trends as in the vertex model (Fig \ref{fig:4}b), suggesting the qualitative picture is robust beyond the formal range of the derivation.

We next investigate the effect of disorder near the depinning transition. We numerically integrate the continuum model for 50 independent disorder realizations at each parameter combination, considering $\gamma\in[50,100]$ at fixed $\tau=5$, with disorder amplitudes $\Delta_A\in[0.2,0.8]$. The predicted critical coupling is $\gamma_{\mathrm{crit}}=65(2)$, as estimated from Eq. $\eqref{eq:depinningbound}$. Simulations are run up to $T_\text{sim}=500 A_0/D_r$ for system sizes $L\in\{32,64,128,256,512\}$, with $N=L^2$. Dynamical exponents are estimated using the $L=256$ systems.

Disorder in the continuum model is represented by a spatially varying field $a_0$, generated by filtering a spatially uniform random field with a Laplacian-of-Gaussian kernel. This procedure introduces spatial correlations into the disorder. The construction of $a_0$, including the convolution procedure and its numerical implementation, is detailed in the Suppl. Mats. C and E.

\begin{figure}

    \centering
    \includegraphics[width=0.47\textwidth]{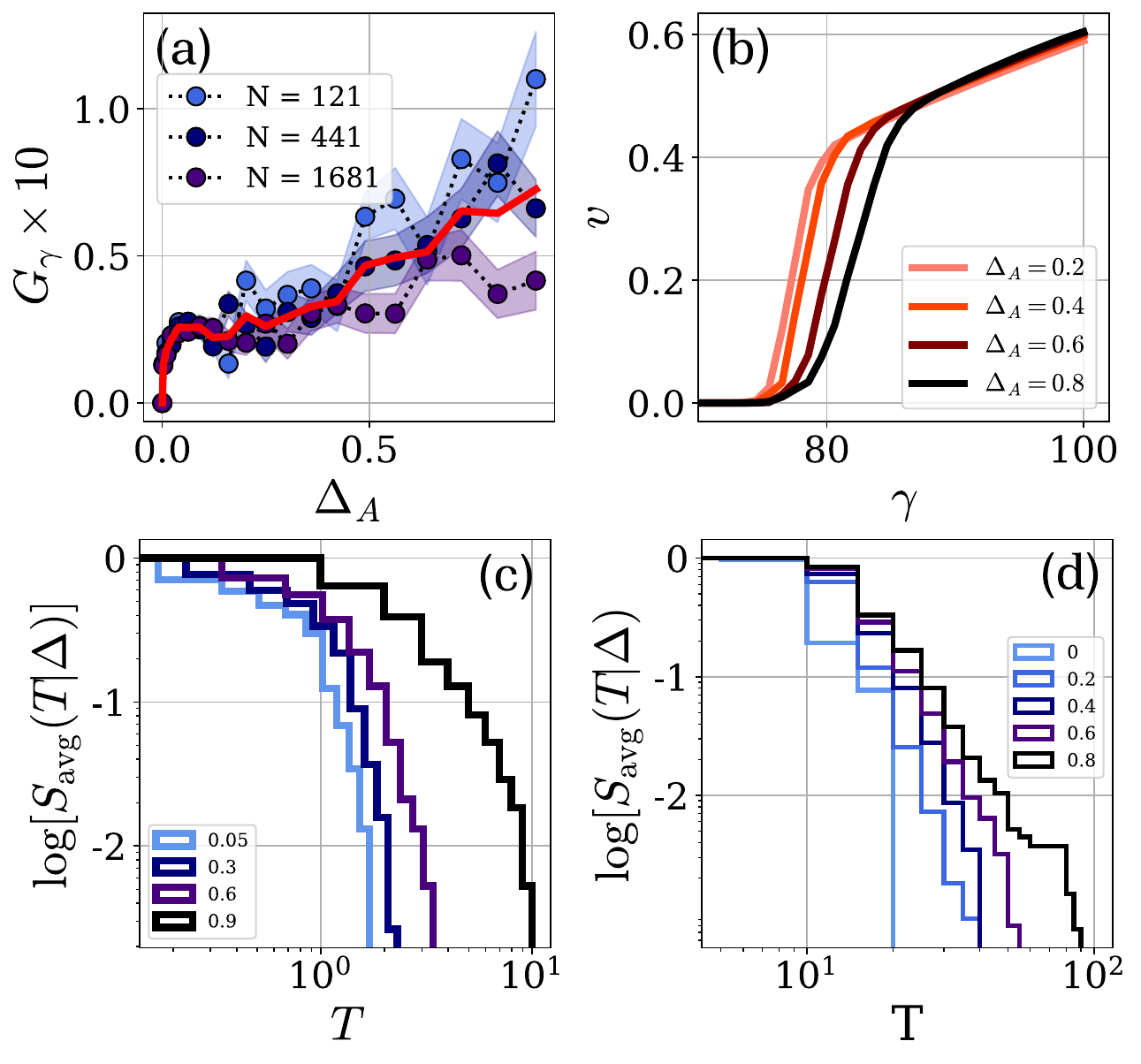}

    \caption{\small a) Relative gain as a function of $\Delta_A$ in the continuum model for multiple system sizes in the subcritical regime.  b) Propagation velocity as a function of $\gamma$ for different values of $\Delta_A$ (log-linear scale). c) Distribution of cluster lifetimes in the subcritical regime across disorder levels for the discrete system ($N=441$). d) Distribution of cluster lifetimes in the subcritical regime across disorder levels for the continuum system ($L=256$).}
    \label{fig:7}
\end{figure}

The gain, defined in Eq. (\ref{eq:gain}), increases systematically with disorder, with little dependence on system size over the sizes considered (Fig. \ref{fig:7}a), qualitatively consistent with the enhancement observed in the discrete model (Fig. \ref{fig:4}b). The depinning transition shifts towards larger $\gamma$ with disorder, by approximately $5\%$ between $\Delta_A=0.2$ and $\Delta_A=0.8$, indicating that disorder hinders sustained propagation (Fig. \ref{fig:7}b).  {In the supercritical regime, the long-time diffuse-interface dynamics can be described by defining the accumulated recruitment $N = \int_0^t m(t'),dt'$. Neglecting elastic relaxation, we obtain an effective equation for the strain at the recruitment interface (Suppl. Mat. D):
\begin{equation}
    \frac{\partial^2 \bar{s}}{\partial \bar{t}^2} + \frac{1}{\tau}\frac{\partial \bar{s}}{\partial \bar{t}} = c^2 \bar{\nabla}^2\bar{s} +  \lambda|\bar{\nabla} \bar{s}|^2+\eta(a_0,\bar{s}),
    \label{eq:propagationboundary}
\end{equation}
where $\eta(\mathbf{\bar r},\bar{s})$ represents the disorder contribution, arising from spatial variations in $a_0$ and depending on the local strain gradients. The effective propagation speed is $c = \sqrt{\gamma h'(-1)/\tau}$, while $\lambda = \gamma h''(-1)/\tau$ controls the nonlinear contribution, with $h$ denoting an effective sigmoid. The resulting equation has the structure of an inertial qKPZ-like equation. In the homogeneous limit, $\eta = 0$, while for $t \gg \tau$ the inertial term becomes negligible and the standard qKPZ-like form is recovered. Although this equation does not describe the interface front directly, it captures the propagation of the strain pulse at the recruitment interface.}
To examine the subcritical dynamics, we fix $\Delta_A$ and sample cluster growth times $T$ uniformly in $\gamma$ across the subcritical region. We then construct the coupling-averaged survival function:
\begin{equation}
    S_\text{avg}(T|\Delta) = \int_{\gamma < \gamma_\text{crit}}{d\gamma P_\text{avg}(t>T,\gamma|\Delta)}.
\end{equation}
This quantity averages over the subcritical region rather than representing the survival function at a single $\gamma$. The survival-function tail broadens systematically with increasing disorder (Figs. \ref{fig:7}c-\ref{fig:7}d) and clusters live longer in the subcritical regime. Rare, locally susceptible regions offer a natural explanation, as in Griffiths-type scenarios in quenched systems \cite{vojta2005critical, vojta2006rare, vojta2009infinite,villa2015eluding,moretti2013griffiths}.

Finally, we examine the recruitment fraction and susceptibility as functions of system size at $\Delta_A=0.8$, obtaining finite-size scaling collapses using isotropic-percolation exponents (Suppl. Mat. G, Fig. 6b–c). We estimate the static exponents from the dependence on $\gamma$ across disorder levels at fixed system size, and the dynamic exponents from the temporal observables described above.

\begin{table}[h!]
    \caption{Measured static and dynamic scaling exponents for the critical and supercritical regimes of the depinning transition. Reference values for GEP and qKPZ are included for comparison.}
    \centering
    \begin{tabular}{|c|c|c|c|c|}\hline
      Exponent &  Critical & Supercrit. & GEP \cite{Munoz1999, Hnatic2025} & qKPZ \cite{mukerjee2023depinning} \\\hline
      $\beta$ & $0.12(2)$ & $-$ & ${5/36}$ & $-$\\\hline
      $\hat{\gamma}$ & $2.3(3)$ & $-$ & ${43/18}$ & $-$\\\hline
      $\zeta$ & $1.41(3)$ & $0.58(3)$ & - & ${0.5-0.6}$ \\\hline
      $D_f$ & $1.88(3)$ & $1.999(1)$ & ${91/48}$ & ${2}$ \\\hline
    $\beta_W$ & $0.96(9)$ & $0.55(8)$ & - & ${0.4-0.6}$\\\hline
 $1/z$ & $0.78(3)$ & $0.96(1)$ & ${0.885(2)}$ & ${0.9}$ \\\hline
 $\alpha_M$ & $1.58(9)$ & $1.92(3)$ & ${1.68}$ & - \\\hline
    \end{tabular}
    \label{tab:exponents_fits}
\end{table}

The exponents in Table \ref{tab:exponents_fits} are obtained using distinct fitting procedures. The errors are obtained by uncertainty propagation of the fit error at each $\Delta_A$ combined with the spread across $\Delta_A$. The order-parameter exponent  $\beta$ and susceptibility exponent $\hat{\gamma}$ are extracted from log-log fits of the ensemble averages against the control parameter $\gamma$, following finite-size scaling with standard percolation exponents. The roughness exponent $\zeta$ and fractal dimension $D_f$ are obtained from log-log fits relating the interface width $W$ and cluster mass $M$ to the gyration radius $R_g$. The dynamic exponents $\beta_W$, $z$ and $\alpha_M$ are obtained from logarithmic derivatives over the interval of sustained growth. Details of the fitting procedures and conversions between conventions used in the literature are provided in Suppl. Mat. F \cite{Munoz1999, Hnatic2025}. 

The measured dynamic exponents are broadly consistent with the general epidemic process (GEP) and quenched Kardar-Parisi-Zhang (qKPZ) universality classes within numerical precision.  The exponent values show little systematic dependence on disorder, except at $\Delta_A = 0.2$. where the narrower critical region may limit the resolution of the fixed sampling in $\gamma$ (Suppl. Mat. F). The main deviation is in $1/z$ at criticality. In the supercritical regime, the measured scaling is consistent with the ballistic character predicted by the derived interface equation, Eq. (\ref{eq:propagationboundary}) \cite{mukerjee2023depinning}.

\section{Final Remarks}
\label{sec:5}
We investigate how geometric heterogeneity affects recruitment dynamics. We first characterized the homogeneous system using numerical simulations and a one-dimensional effective model, identifying two dimensionless parameter ratios ($\gamma_0/s_\text{thr}$ and $\tau_m/\tau_r$) that determine whether an initial perturbation can propagate and recruit neighboring cells (Fig. \ref{fig:2}).
Introducing geometric disorder through vertex displacements, we find similar first-neighbor recruitment in the one- and two-dimensional models (Fig. \ref{fig:3}), suggesting a common mechanism for the disorder-induced change in recruitment probability. At the scale of global recruitment, however, the two dimensional system exhibits an enhancement of recruitment and propagation front reach, particularly pronounced at strong disorder, quantified by the gain metric (Fig. \ref{fig:4}).
Recruitment is biased toward susceptible cells: as disorder increases, cells with smaller-than-average rest area are recruited more often than expected  (Suppl. Mat. G, Fig. 5c–d). The myosin profiles decay gradually rather than sharply (Fig. \ref{fig:5}c-\ref{fig:5}d), indicating that cells outside these paths are also recruited. Together with the radial strain profiles and the conditional recruitment probability, this supports a picture in which paths of susceptible cells transmit strain to stiffer neighbors. 

We proposed a continuum model that reproduces the increased gain with disorder across different system sizes (Fig. \ref{fig:7}a) and revealed a depinning transition, where the recruitment cluster undergoes sustained growth (Fig. \ref{fig:6}), also observed in similar phenomenological models \cite{parmar2025spontaneous, abhishek2025excitability}. In the supercritical regime, the strain dynamics at the interface are described by an inertial qKPZ-like equation, Eq. (\ref{eq:propagationboundary}). Since the derived equation recovers standard qKPZ at long timescales we do not expect the inertial term to affect the asymptotic behavior. The scaling analysis further characterizes the depinning transition. The static exponents are closest to those of isotropic percolation, while the dynamic exponents are more compatible with GEP near the transition and with qKPZ in the supercritical regime (Table \ref{tab:exponents_fits}) \cite{bizhani2012discontinuous,atis2015experimental,saberi2016universality, grassberger2020morphological, mukerjee2023depinning,durin2024earthquakelike}. These results indicate that the transition exhibits a percolation-like critical structure and is consistent with the qKPZ-type interface description obtained from the continuum model. 

Below the depinning threshold, quenched geometric disorder creates regions of high local susceptibility that can sustain recruitment even where the homogeneous system is subcritical (Figs. \ref{fig:4}b, \ref{fig:7}a). A localized perturbation can then propagate through a chain of locally susceptible regions, producing longer-lived and more extended clusters. The broadening of lifetime distributions with disorder is consistent with this picture and reminiscent of rare region effects in other quenched systems (Figs. \ref{fig:7}c-\ref{fig:7}d)  \cite{vojta2005critical, vojta2006rare, vojta2009infinite, villa2015eluding,moretti2013griffiths,villa2015eluding,moretti2013griffiths}. 

In vertex models, the shape parameter controls the rigidity transition of epithelial tissues and disorder has been shown to shift systems towards more fluid-like mechanical states \cite{staple2010,bi2015density,merkel2019minimal, arzash2025rigidity,damavandi2025universality,liu2021topological}.  We conclude that increasing disorder produces a larger population of floppy cells, which may be particularly susceptible to deformation. This may be the case for highly concave cells and provides a potential additional contribution to the observed enhancement. {This is particularly relevant for the continuum model, where the shape parameter is held constant and its potential contribution to disorder-enhanced recruitment is therefore not explicitly represented. The vertex-model results, however, already incorporate this effect through the geometric deformation of individual cells}. T1 transitions are disabled to isolate geometric effects, at the strongest disorder this may affect highly distorted cells, and including topological rearrangements is a natural extension.

The considered range of disorder, $\Delta_A = 0.05-0.9$ corresponds to an area coefficient of variation $CV= \sqrt{3 \Delta_A/2\pi^2}$ of about $0.1-0.4$ (Suppl. Mat. B, Eq. (21)), comparable to values reported for healthy and cancerous epithelia \cite{chang1991coefficient,ishikawa2002nuclear,denais2014nuclear,nguyen2016highly}. In biological terms, the pinned and sustained regimes correspond to activation that remains confined near a perturbation versus activation that spans the tissue, as in localized versus tissue-wide calcium and ERK signaling \cite{narciso2015, hino2020erk}. The strongest disorder level considered may be viewed as an extreme bound, since the enhancement is already apparent at $\Delta_A = 0.6$. Of particular interest, cancer cells exhibit a higher nuclear area variability than healthy epithelial tissues \cite{ishikawa2002nuclear, nguyen2016highly}. Additionally, they have altered signaling and mechanical responses, including more persistent and coherent contractile pulses \cite{xin2023biophysics,tang2025collective}. While size heterogeneity is only one of several factors affecting mechanotransduction, it may represent a relevant contribution. 

While biological systems have several properties making it difficult to test out the role of geometric heterogeneity, an alternative route concerns synthetic materials, in particular reactive gels, like the Belousov-Zhabotinsky gel. These present an exciting possible toolkit to experimentally test isolated properties and their impact on the propagation of contractile pulses, and we hope in the future, our results may be tested in such a system \cite{yashin2012mechano, benoit2021self, mallphanov2025autonomous, goth2025collective}.

\section{Acknowledgements}
\begin{flushleft}

The authors acknowledge financial support from the Portuguese Foundation for Science and Technology (FCT) under the contracts:
\href{https://doi.org/10.54499/UID/PRR2/00618/2025}{UID/PRR2/00618/2025}
(https://doi.org/10.54499/UID/PRR2/00618/2025), 
\href{https://doi.org/10.54499/UID/PRR/00618/2025}{UID/PRR/00618/2025}
(https://doi.org/10.54499/UID/PRR/00618/2025), 
\href{https://doi.org/10.54499/UID/00618/2025}{UID/00618/2025}
(https://doi.org/10.54499/UID/00618/2025) and 
\href{https://doi.org/10.54499/UIBD/154422/2022}{UIBD/154422/2022}
(https://doi.org/10.54499/UIBD/154422/2022). The authors acknowledge the European Research Council (ERC) for funding under the European Union's Horizon Europe research and innovation programme (Synergy Grant Agreement no. \href{https://doi.org/https://doi.org/10.3030/101224324}{ERC-2025-SyG-101224324}, project RODIN).

\end{flushleft}

\section{Data Availability}
The simulation data generated during this study are not publicly available, but the code used to generate and analyze the data will be made available upon request, and all relevant simulation parameters are provided in the Supplemental Material.




\bibliography{biblio}

\end{document}